\DocumentMetadata{lang=en-GB, pdfversion=2.0, testphase={phase-II,sec,graphic,float}}

\documentclass[chapter]{evolving-scholar}

\usepackage{array} 
\usepackage{placeins} 
\usepackage{needspace} 
\fancypagestyle{eschapterfirst}{\fancyhf{}\fancyfoot[C]{\fontsize{9}{11}\selectfont\thepage}}

\paperdoi{XX.XXXX/XX.XXXX}             
\bookisbn{978-0-0000-0000-0}         

\title{Public Transport Accessibility Levels (PTAL) in Beirut and the Implications of Using Different AI-Derived Population Datasets}

\addauthor*{N.}{Sari Aslam}{1}{0000-0001-8858-5514}{n.aslam.11@ucl.ac.uk}
\addauthor{N.}{Tzivanakis}{1}{0000-0002-3983-8885}{}
\addauthor{A.}{Agarwal}{2}{0009-0006-7697-3011}{}
\addauthor{M. T.}{Kurbucz}{1}{0000-0002-0121-6781}{}
\addauthor{C.}{Zhong}{3}{0000-0003-3582-1266}{}

\addaffiliation{1}{Institute for Global Prosperity (IGP), University College London, United Kingdom}
\addaffiliation{2}{Department of Political Science, University College London, United Kingdom}
\addaffiliation{3}{Centre for Advanced Spatial Analysis (CASA), University College London, United Kingdom}

\keywords{Public Transport Accessibility Levels (PTAL), Gridded population data, Data scarcity, Computational urbanism, Global South}

\begin{document}

\maketitle
\noindent{\footnotesize\textsuperscript{*}~Corresponding author: \href{mailto:n.aslam.11@ucl.ac.uk}{n.aslam.11@ucl.ac.uk}}\par\medskip

\begin{abstract}
Many Global South cities rely on AI-derived population data for planning when census information is outdated or spatially coarse. These datasets differ in how they allocate people, which may affect planning decisions, particularly in Lebanon, where no census has been conducted since 1932. This chapter uses public transport accessibility levels (PTAL) and AI-derived population data to assess how dataset choice affects the estimated share of residents in the least- and best-served areas. First, PTAL values are calculated for Beirut's formal bus network on a 100~m grid. Second, four AI-derived population datasets, namely WorldPop 2020 (unconstrained), WorldPop 2025 (constrained), Meta's High Resolution Settlement Layer (HRSL) 2020 and the Global Human Settlement Population Grid (GHS-POP) 2020, are allocated to the same grid. Third, comparisons are conducted at two levels: (i) cell-level agreement, measured using pairwise Jaccard similarity for the most populated cells across different thresholds and (ii) neighbourhood-level comparisons of population shares in varying numbers of the least- and best-served neighbourhoods, ranked by their mean Access Index. At the cell level, spatial agreement is limited, although Meta HRSL and GHS-POP exhibit the highest Jaccard similarity at every threshold examined. At the neighbourhood level, estimated population shares differ less across datasets in the best-served neighbourhoods (Amlieh, Qobayat and Hôtel Dieu) than in the least-served (Horch, Tariq El-Jdideh and Mar Elias). Despite these differences, neighbourhood-level population patterns are more consistent across datasets. Cell-level planning decisions should therefore be checked against multiple datasets or local evidence.
\end{abstract}

\section{Introduction}

Public transport enables access to employment, education, and essential services, especially for groups with limited financial resources \parencite{Nie2024}. Poor access to public transport can limit participation in social activities and lead to social exclusion, particularly among vulnerable groups \parencite{Geurs2004}. Understanding how this access is distributed across cities is therefore important. Such assessments require reliable information about transport services and the populations they may serve. However, in many Global South cities, timetable data are incomplete, and census data are outdated or spatially uneven. This makes it difficult to assess both the availability of public transport and the distribution of residents who may depend on it \parencite{Vecchio2020}.

The Public Transport Accessibility Levels (PTAL) method is a supply-side measure that combines walking time to nearby stops, expected waiting time implied by service frequency, and a reliability allowance into an Access Index. The index is then classified into accessibility bands ranging from 1a (very poor) to 6b (excellent) \parencite{TfL2015}. Even though this measure can help identify areas with relatively high and low levels of public transport provision, it does not indicate whether the available services are sufficient to meet transport demand for residents. This supply--demand relationship is reflected in the concept of transit deserts, which describes areas where insufficient public transport provision relative to demand results in unmet transport needs \parencite{Jiao2013}.

Identifying such areas requires information on the spatial distribution of residents as an indicator of potential public transport demand. Gridded population estimates provide this information at a finer resolution than the administrative units whose population totals they distribute \parencite{Leyk2019}. Products such as WorldPop, Meta's High Resolution Settlement Layer (HRSL) and the Global Human Settlement Population Grid (GHS-POP) allocate population counts to regular grid cells using geospatial information, including satellite-derived settlement and land-cover data \parencite{Leyk2019}. In each of these products, machine-learning models shape where people are placed. WorldPop uses random forests \parencite{Stevens2015}, Meta HRSL uses a convolutional neural network to detect buildings, and GHS-POP uses symbolic machine learning to classify built-up surfaces \parencite{Schiavina2024}, as summarised in \tabref{tab:products}. We refer to them collectively as AI-derived population products. These estimates can be combined with public transport accessibility measures to assess how many residents live in areas with different levels of service \parencite{Stiller2025}. However, the products differ in their input data, reference years and population-allocation approaches, including whether allocation is constrained to built-up areas \parencite{Leyk2019}. As a result, products may identify different concentrations of residents, particularly at fine spatial scales, and produce different estimates of the population experiencing low accessibility \parencite{Leyk2019,Stiller2025}. This study therefore asks whether sensitivity to the choice of population dataset varies across neighbourhoods with contrasting levels of public transport provision in data-scarce cities.

This chapter first measures accessibility to Beirut's formal Ahdab Commuting \& Trading Company (ACTC) bus network using PTAL on a 100~m grid. Second, it compares four gridded population products after aligning them with the PTAL grid through area-weighted interpolation. Third, holding PTAL results constant across all four products, the analysis compares Beirut's total population estimates, agreement on the most populated 100~m grid cells, and population shares in the least- and best-served neighbourhoods.

The contributions of this study are summarised below:
\begin{itemize}
  \item To the best of our knowledge, the first PTAL assessment of Beirut's formal ACTC bus network, showing how accessibility varies across the governorate.
  \item A comparison of four AI-derived gridded population products on the same PTAL grid, examining how population dataset choice influences the assessment of potential public transport demand at both cell and neighbourhood levels.
\end{itemize}

The next section introduces the study area and datasets, followed by the methodology for PTAL calculation, population allocation and comparison. The Results present cell- and neighbourhood-level findings, followed by a discussion of their implications and limitations.

\section{Study Area and Data}

\begin{figure}[ht]
  \caption{Study area showing Beirut neighbourhoods with ACTC bus routes and stops}
  \label{fig:studyarea}
  \centering
  \includegraphics[width=0.85\linewidth, alt={Map of Beirut Governorate showing its neighbourhood boundaries and the nine ACTC bus lines with their stops, with an inset locating Beirut in Lebanon.}]{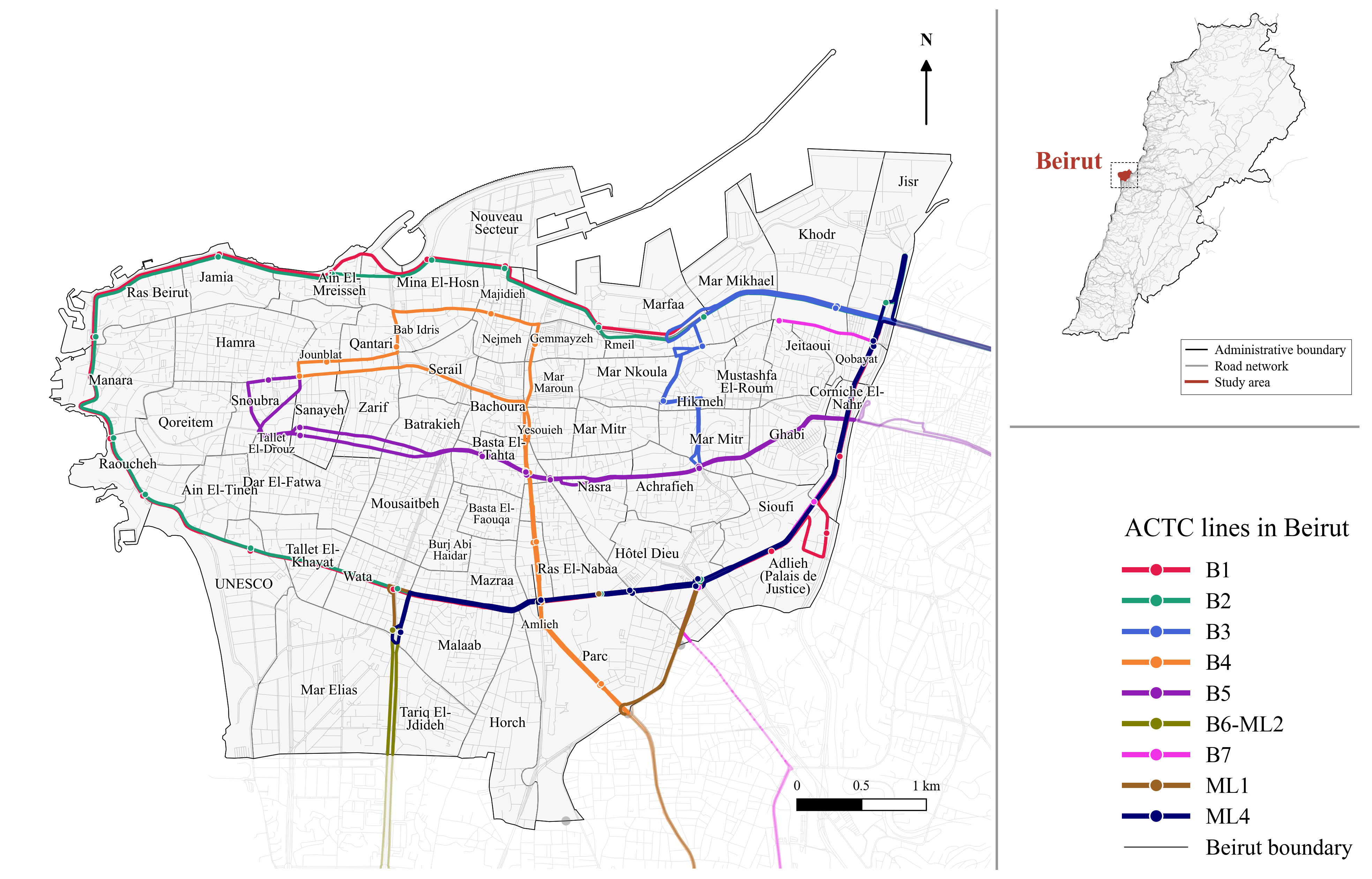}
\vspace{\baselineskip}
\end{figure}

Beirut Governorate covers about 21~km\textsuperscript{2} on the Mediterranean coast and is divided into 59 neighbourhoods, the OCHA admin-4 units used in this study, ranging from under 0.1~km\textsuperscript{2} to 1.2~km\textsuperscript{2}. Lebanon has held no national census since 1932 \parencite{Verdeil2019}. \figref{fig:studyarea} shows the study area, its neighbourhoods and the ACTC bus network.

Beirut's transport system has historically relied on road-based services, including buses, minibuses and shared taxis, alongside extensive private car use \parencite{Assaf2021,AlShaar2022}. ACTC launched a formal bus network in Lebanon in 2024 as a public--private partnership \parencite{ACTC2026}. Informal services remain in use \parencite{Assaf2021}. Before the ACTC network was introduced, public transport carried an estimated 30\% of trips in Greater Beirut, almost entirely by shared taxis, vans and buses \parencite{UNDP2019}.

\needspace{6\baselineskip}
This study uses three types of spatial data, namely public transport data, gridded population estimates and administrative boundaries. Public transport data were obtained from ACTC in July 2026 and comprise ten lines with 316 bus stops across Lebanon. Within the Beirut Governorate boundary, this study uses nine lines and 76 stops \parencite{ACTC2026}. The data include bus routes, stop locations and a timetable of operating hours (about 05:30--19:00), with headways of 10--30 minutes by time of day.

Four gridded population products were used: WorldPop 2020 unconstrained \parencite{WorldPop2018}, WorldPop R2024B for 2025 (constrained) \parencite{Bondarenko2024}, Meta HRSL 2020 \parencite{Meta2022} and GHS-POP from the GHSL R2023A release for 2020 \parencite{Schiavina2023}. All four products use the same 2002 population estimates for Lebanon's smallest administrative units, recorded in the Gridded Population of the World (GPWv4). The products update these totals using United Nations (UN) population estimates, then distribute people across grid cells. However, the products use different revisions of the UN estimates, different reference years and different methods to decide where people live (\tabref{tab:products}). For instance, WorldPop 2020 unconstrained allows population to be assigned to any land cell, including cells outside mapped settlements. The other three products restrict population allocation to mapped settlements or buildings. WorldPop 2025 uses mapped settlement areas, Meta HRSL uses detected buildings, and GHS-POP distributes people according to built-up volume. For WorldPop 2020 (unconstrained), this study uses the UN-adjusted version, which scales the national total to the UN World Population Prospects (WPP) 2019 estimate. The four products estimate different population totals for Beirut Governorate: 582,191 residents in WorldPop 2020 unconstrained, 481,546 in WorldPop 2025 constrained, 577,862 in Meta HRSL 2020 and 368,565 in GHS-POP 2020.

\begin{table}[ht]
  \caption{Gridded population products used in this study}
  \label{tab:products}
  \centering
  \small
  \setlength{\tabcolsep}{4pt}
  \begin{tabular}{>{\raggedright\arraybackslash}p{0.13\linewidth}
                  >{\raggedright\arraybackslash}p{0.09\linewidth}
                  >{\raggedright\arraybackslash}p{0.08\linewidth}
                  >{\raggedright\arraybackslash}p{0.12\linewidth}
                  >{\raggedright\arraybackslash}p{0.12\linewidth}
                  >{\raggedright\arraybackslash}p{0.35\linewidth}}
    \toprule
    Product & Reference year & UN WPP revision & Native resolution & Where population is placed & Allocation basis \\
    \midrule
    WorldPop unconstrained & 2020 & 2019 & 3 arc sec ($\approx$93 $\times$ 77~m) & All land cells & Random forest model of covariates such as land cover, roads and night-time lights \parencite{Stevens2015} \\
    WorldPop constrained (R2024B) & 2025 (projection) & 2024 & 3 arc sec ($\approx$93 $\times$ 77~m) & Mapped settlement extents & Random forest model within settlement extents \\
    Meta HRSL & 2020 & Not stated & 1 arc sec ($\approx$31 $\times$ 26~m) & Cells with detected buildings & Buildings detected in high-resolution satellite imagery with a convolutional neural network \\
    GHS-POP (R2023A) & 2020 & 2022 & 100~m & Built-up cells & Built-up volume from GHSL layers. Built-up surface classified from Sentinel-2 and Landsat imagery by symbolic machine learning, height from global elevation models \parencite{Schiavina2024} \\
    \bottomrule
  \end{tabular}
  \floatnote{Arc sec (arc-second) is a unit of angle equal to 1/3600 of a degree. Cell sizes given in arc-seconds are converted to approximate metres at Beirut's latitude. UN WPP = United Nations World Population Prospects. The year shows the revision used to adjust each product's population total.}
\end{table}

Finally, neighbourhood boundaries were obtained from the OCHA/HDX Lebanon administrative level 4 (admin-4) dataset \parencite{OCHA2024}, which identifies 59 neighbourhoods within Beirut Governorate.

\section{Methodology}

\subsection{Computing PTAL for Beirut}

PTAL was calculated for Beirut Governorate using an adapted version of the Transport for London (TfL) method \parencite{SariAslam2025b,TfL2015}. The analysis used a 100~m grid of 2,359 cells, clipped to the governorate boundary and covering 21.4~km\textsuperscript{2}, with partial cells along the boundary. Each cell was assigned to the neighbourhood containing its representative point. Only bus stops within the governorate were used. Each ACTC line was treated as a single service, using its nearest stop to each cell centroid, regardless of travel direction. Stops beyond 640~m were excluded, following TfL's maximum walking-distance threshold for bus services. Walking time was calculated by dividing the Euclidean distance to the selected stop by a walking speed of 80~m/min (Equation~1), as listed in \tabref{tab:ptal}.\pagebreak\newline Service frequencies were taken from the ACTC timetable for the morning peak (08:15--09:15), expressed as buses per hour in one direction. Average waiting time (AWT) was calculated as half the service headway plus a two-minute reliability allowance (Equation~2). For each line, walking and waiting times were added to obtain total access time (TAT) in Equation~3, which was then converted into an equivalent doorstep frequency (EDF) in Equation~4. The Access Index (denoted AI in \tabref{tab:ptal}, following TfL notation) was calculated by giving full weight to the line with the highest EDF and half weight to all remaining lines (Equation~5). The total Access Index sums the indices across public transport modes (Equation~6). As the analysis includes only the formal bus network, $\mathit{AI}_{\mathrm{total}}$ equals $\mathit{AI}_{\mathrm{bus}}$.

\begin{table}[ht]
  \caption{PTAL calculation steps and equations}
  \label{tab:ptal}
  \centering
  \begin{tabular}{lll}
    \toprule
    Parameters & Formula & Equation \\
    \midrule
    Walking Time & $\mathit{WT} = \dfrac{\text{distance } (d)}{\text{walking speed } (v)}$ & 1 \\[2ex]
    Average Waiting Time & $\mathit{AWT} = 0.5 \times \dfrac{60}{\text{frequency}} + \varepsilon_{\mathrm{bus}}$ & 2 \\[2ex]
    Total Access Time & $\mathit{TAT} = \mathit{WT} + \mathit{AWT}$ & 3 \\[1ex]
    Equivalent Doorstep Frequency & $\mathit{EDF} = 0.5 \times \dfrac{60}{\mathit{TAT}}$ & 4 \\[2ex]
    Access Index & $\mathit{AI}_{\mathrm{bus}} = \mathit{EDF}_{\max} + 0.5 \times \text{(all other EDFs)}$ & 5 \\[1ex]
    Total Access Index & $\mathit{AI}_{\mathrm{total}} = \sum_{m} \mathit{AI}_{m}$ & 6 \\[1ex]
    Min--max rescaling of the Access Index & $\mathit{AI}^{*} = \dfrac{\mathit{AI} - \mathit{AI}_{\min}}{\mathit{AI}_{\max} - \mathit{AI}_{\min}}$ & 7 \\
    \bottomrule
  \end{tabular}
\end{table}

TfL's absolute PTAL thresholds reflect London's substantially higher level of public transport provision. To distinguish access levels within Beirut's network, Access Index values were rescaled using the minimum and maximum values across cells (Equation~7). The rescaled values were then classified into eight levels using k-means clustering \parencite{Su2023}. Cells with no stop within 640~m are assigned an Access Index of zero and classified as level~1.

\subsection{Allocating Population to the Grid}

\begin{figure}[ht]
  \caption{Area-weighted interpolation of a population raster onto the 100~m PTAL grid (population values are illustrative)}
  \label{fig:interp}
  \centering
  \includegraphics[width=0.93\linewidth, alt={Four-panel diagram: native population pixels, the pixels overlaid by the 100 m PTAL grid, pixel populations split by overlap area, and grid cells summing the population they receive.}]{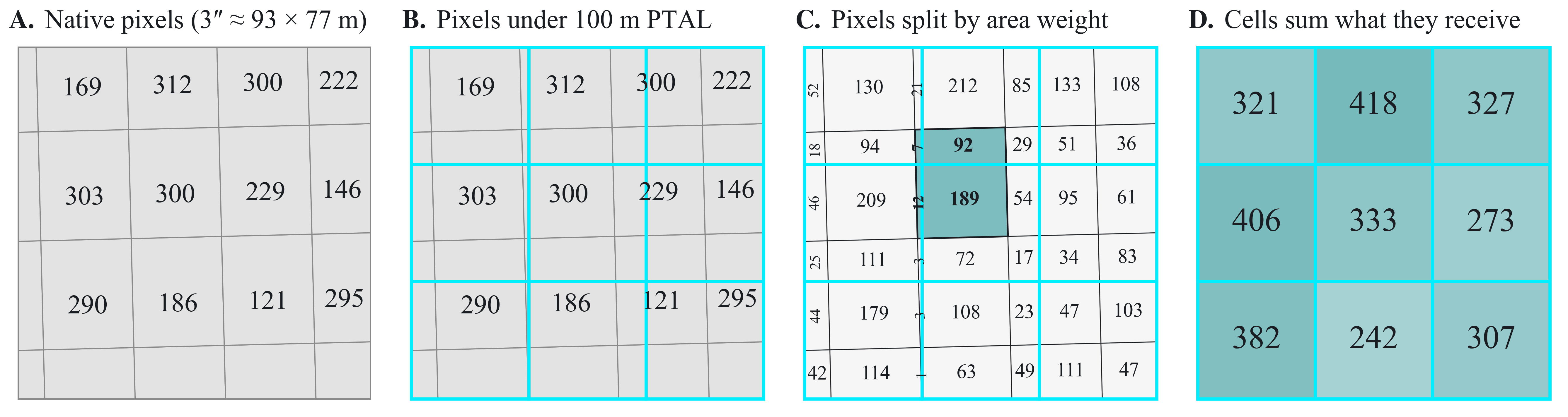}
\end{figure}

The population raster products have different native pixel sizes. To align them with the accessibility analysis, each raster was transferred to the 100~m PTAL grid using area-weighted interpolation \parencite{Goodchild1980}, as illustrated in \figref{fig:interp}. First, each raster pixel was converted into a polygon in UTM zone 36N, retaining its population count. Second, the pixel polygons were intersected with the PTAL grid cells. Third, each pixel's population was allocated to the overlapping cells in proportion to the area of overlap. Fourth, the contributions from all overlapping pixels were summed for each grid cell. This process produced population estimates for the same 2,359 grid cells used in the PTAL analysis.

\subsection{Comparison Measures}

Each 100~m grid cell $i$ carries one fixed Access Index $\mathit{AI}_i$ (Equation~6) representing public transport supply, and four population estimates representing potential demand, one from each product after area-weighted allocation. To account for differences in estimated population totals across products, each cell's population count is divided by the corresponding product's citywide total (\eqnref{eq:share}).

\setcounter{equation}{7}
\begin{equation}
  s_{i,k} = \frac{P_{i,k}}{\sum_{i=1}^{N} P_{i,k}}
  \label{eq:share}
\end{equation}
where $s_{i,k}$ is the share of Beirut's population assigned to cell $i$ by population product $k$, $P_{i,k}$ is the estimated number of residents in cell $i$ according to product $k$, $N$ is the total number of grid cells and $k = 1, \dots, 4$ identifies the four population products.

Agreement between products is then assessed at both the cell and neighbourhood levels. At the cell level, the question is whether the four products point to the same locations as the most populated, as these locations may indicate areas of high public transport demand. For each product $k$, all 2,359 cells are ranked by their population share $s_{i,k}$ (\eqnref{eq:share}). Pairwise Jaccard similarity ($J_{k,l}$) between two products $k$ and $l$ (\eqnref{eq:jaccard}) is calculated across different thresholds of the most populated cells to assess sensitivity.
\begin{equation}
  J_{k,l} = \frac{\lvert T_k \cap T_l \rvert}{\lvert T_k \cup T_l \rvert}
  \label{eq:jaccard}
\end{equation}
where $T_k$ and $T_l$ are the sets of the most populated cells identified by products $k$ and $l$, respectively, at each threshold. The numerator is the number of cells shared by both sets, while the denominator is the total number of distinct cells appearing in either set.

For the neighbourhood-level comparison, the mean Access Index of each neighbourhood is calculated using all its grid cells (\eqnref{eq:meanai}).
\begin{equation}
  \overline{\mathit{AI}}_j = \frac{1}{N_j} \sum_{i \in C_j} \mathit{AI}_i
  \label{eq:meanai}
\end{equation}
where $C_j$ is the set of grid cells assigned to neighbourhood $j$, $N_j$ is the number of these cells and $\mathit{AI}_i$ is the Access Index of cell $i$ (Equation~6).

Neighbourhoods are ranked by their mean Access Index to identify the $n$ least- and $n$ best-served neighbourhoods, where $n$ ranges from 1 to 10. The results for $n = 3$ are presented as an illustrative example to examine whether sensitivity to population dataset choice differs between contrasting levels of public transport provision. For each of the four population products, the population shares of all grid cells (\eqnref{eq:share}) are summed separately for each group and compared across products.

\FloatBarrier

\section{Results}

\subsection{Spatial Distribution of Public Transport Accessibility}

\begin{figure}[!htbp]
  \caption{Public Transport Accessibility Levels (PTAL) for Beirut's formal bus network during the morning peak (08:15--09:15), classified into eight Beirut-relative levels on a 100~m grid}
  \label{fig:ptal}
  \centering
  \includegraphics[width=0.75\linewidth, alt={Map of Beirut PTAL levels 1 to 8 on a 100 m grid. The highest levels are in the south-central and eastern neighbourhoods; level 1 dominates Mar Elias, Tariq El-Jdideh, Horch and the north-east.}]{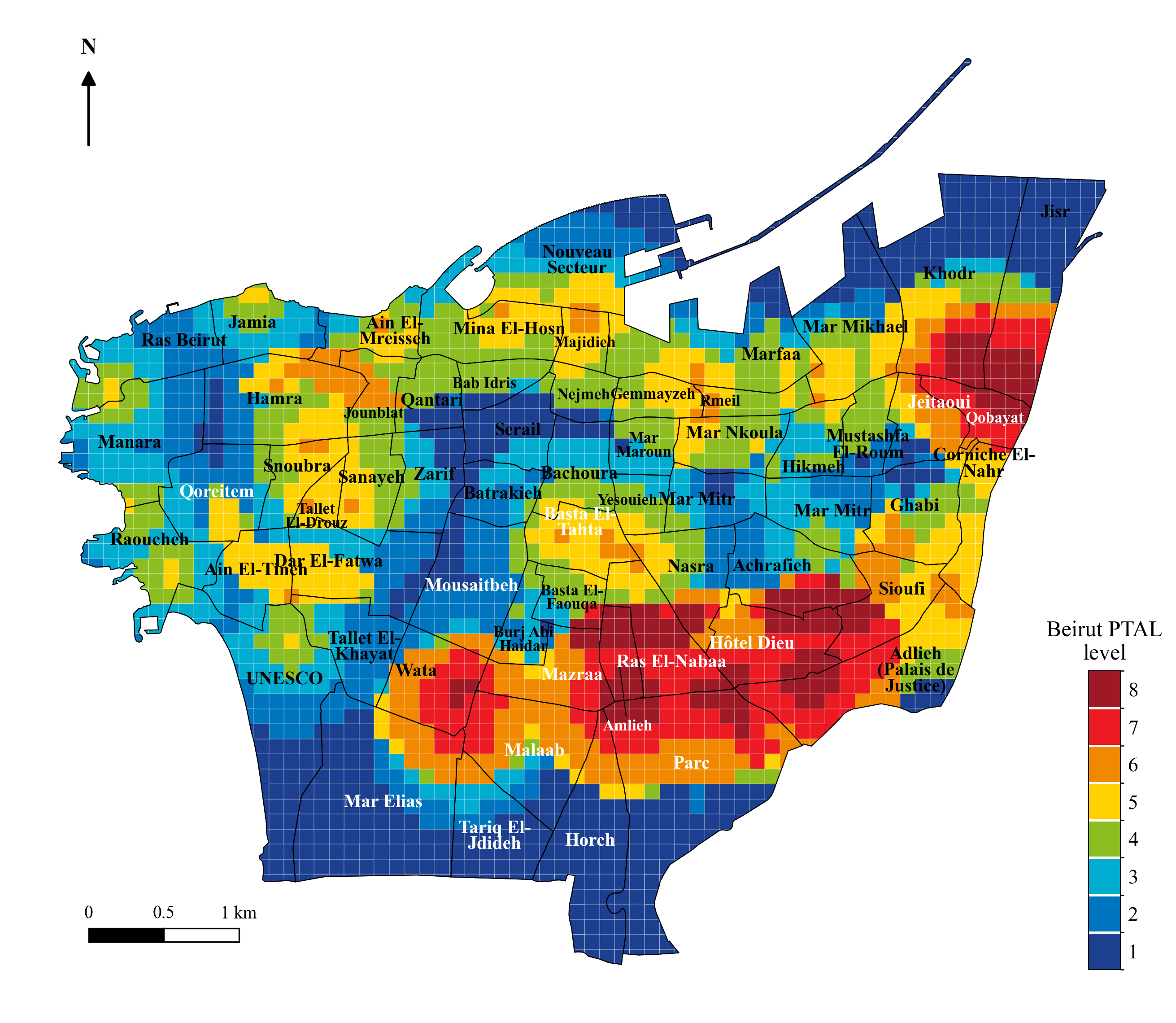}
\end{figure}

Public transport access to the formal bus network is uneven across Beirut (\figref{fig:ptal}). Of the 2,359 grid cells, 23.1\% fall in Beirut-relative PTAL level~1 and a further 13.6\% in level~2, while 20.6\% fall in levels 6 to 8.

The highest PTAL levels (7 and 8) are concentrated around Amlieh, Ras El-Nabaa, Hôtel Dieu, Mazraa and Parc, with another cluster towards Qobayat and Jeitaoui in eastern Beirut. Levels 3--5 cover much of the central and western city.

Low accessibility is concentrated in several parts of Beirut, particularly Tariq El-Jdideh, Mar Elias, Horch and southern Mousaitbeh, where extensive areas fall within level~1. Additional low-accessibility cells occur along parts of the northern waterfront and eastern boundary. Together, these patterns indicate a geographically uneven distribution of accessibility to Beirut's formal bus network, with the lowest levels in the south-west.

\subsection{Cell-Level Population Distribution and Spatial Agreement}

\begin{figure}[!t]
  \caption{Population shares per 100~m grid cell in Beirut across four gridded population products: (A) WorldPop 2020 unconstrained, (B) WorldPop 2025 constrained, (C) Meta HRSL 2020 and (D) GHS-POP 2020}
  \label{fig:pop}
  \centering
  \includegraphics[width=0.85\linewidth, alt={Four maps of Beirut showing each grid cell's share of the product's total population for WorldPop 2020, WorldPop 2025, Meta HRSL 2020 and GHS-POP 2020, on a common eight-class scale.}]{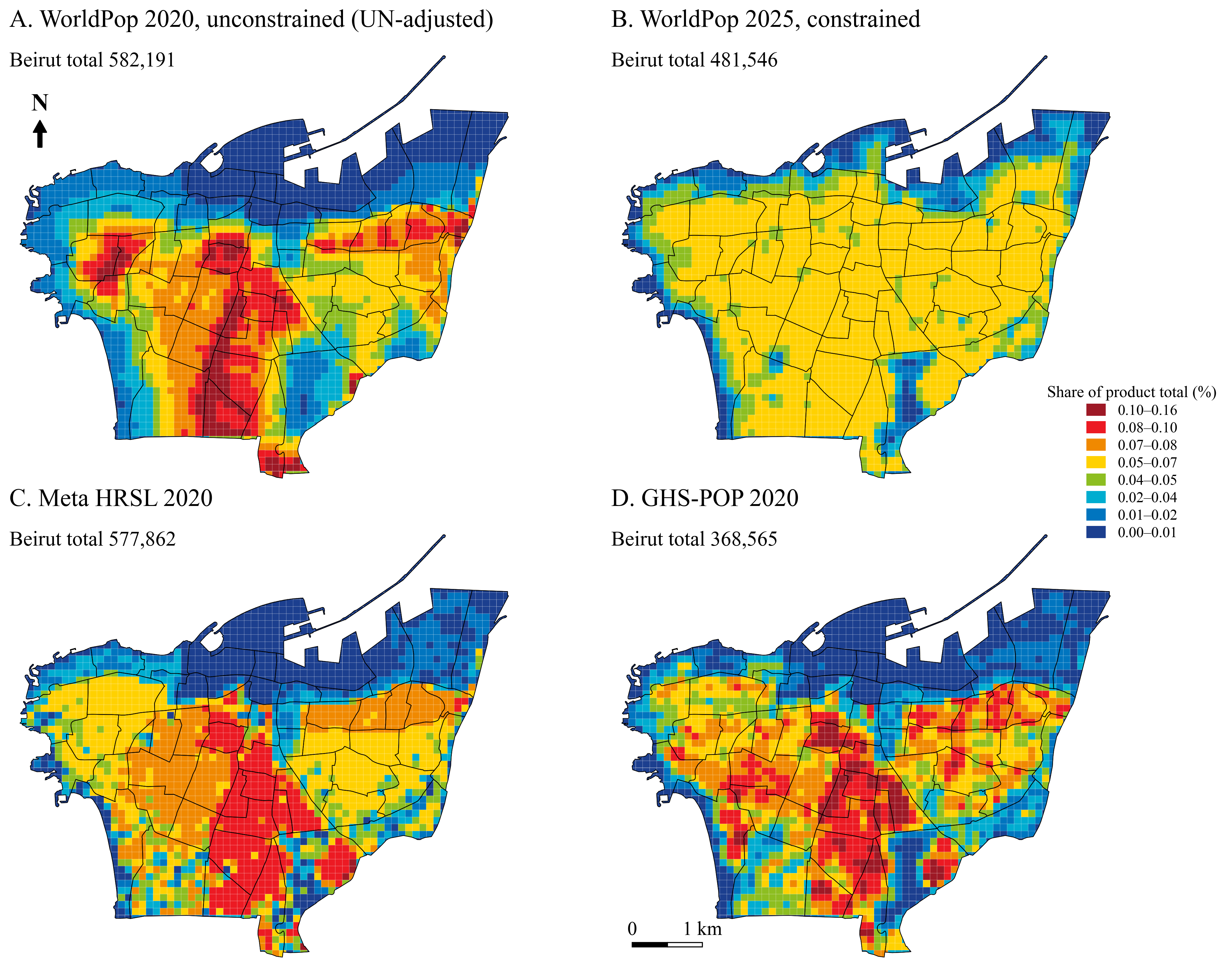}
\vspace{\baselineskip}
\end{figure}

The four gridded population products distribute residents differently across Beirut's 100~m grid (\figref{fig:pop}). Each map shows the share of the product's Beirut total assigned to each cell (\eqnref{eq:share}), classed into eight Jenks natural-break classes. WorldPop 2020 unconstrained places its highest shares in a band running from Qoreitem in the west through Basta El-Tahta to Tariq El-Jdideh, Mar Elias and Horch in the south, with further high cells along the eastern edge. WorldPop 2025 constrained does not reach the three highest classes anywhere. Its shares remain in the middle of the range across almost the entire built-up area. Meta HRSL 2020 and GHS-POP 2020 place their highest shares in the same south-central neighbourhoods (Malaab, Horch, Mazraa, Ras El-Nabaa and Parc), while GHS-POP is more fragmented. In all four products, the lowest class covers the port, the central district and the coastal strip. These classes are used only to visualise spatial patterns in population distribution. Quantitative comparisons are based on the underlying cell- and neighbourhood-level population estimates.

\begin{figure}[t]
  \caption{Sensitivity analysis at the cell and neighbourhood levels. (A) Pairwise Jaccard similarity between population products. (B) Cumulative population shares in the least- and best-served neighbourhoods}
  \label{fig:sensitivity}
  \centering
  \includegraphics[width=0.85\linewidth, alt={Two line charts. Panel A shows pairwise Jaccard similarity for the six product pairs as the share of most populated cells compared rises from the top 1 to 50 percent. Panel B shows the cumulative share of Beirut's estimated population in the 1 to 10 least-served and best-served neighbourhoods for the four products, with shaded bands for the range across products.}]{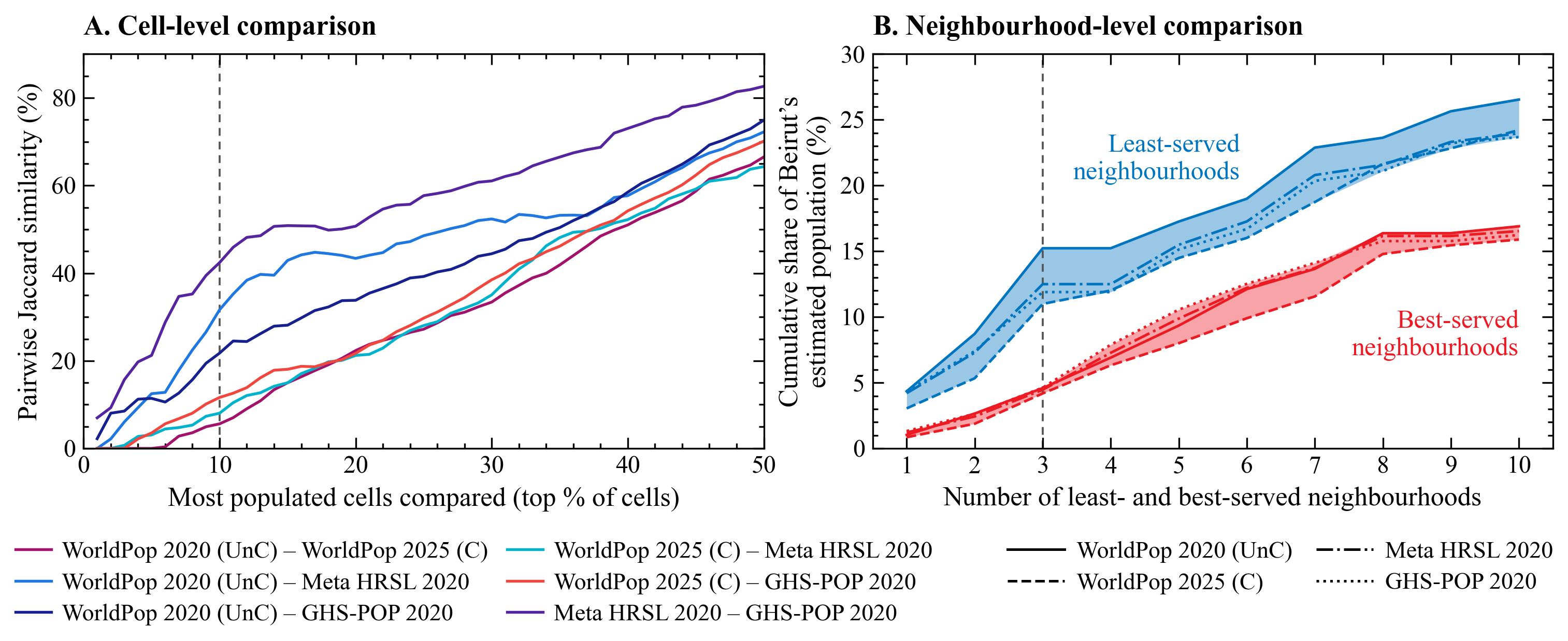}
  \floatnote{In panel B, neighbourhoods are ranked by mean Access Index and the shaded bands show the range across the four products. The dashed vertical lines mark the 10\% threshold in panel A and $n = 3$ in panel B, which are the examples reported in the text. UnC = unconstrained, C = constrained.}
\end{figure}

\figref{fig:sensitivity}A illustrates the spatial agreement between population products across different selection thresholds. At the 10\% threshold, for instance, Jaccard similarity is highest between Meta HRSL 2020 and GHS-POP 2020 (42.4\%), while the lowest agreement occurs between WorldPop 2020 unconstrained and WorldPop 2025 constrained (5.6\%). Although spatial agreement increases as more cells are included, Meta HRSL and GHS-POP agree most closely at every threshold.

\subsection{Neighbourhood-Level Accessibility and Population Comparison}

Neighbourhoods are ranked by their mean Access Index, independently of the population products. This ranking identifies Horch, Tariq El-Jdideh and Mar Elias as the least-served, and Amlieh, Qobayat and Hôtel Dieu as the best-served. Across all group sizes, the estimated population shares vary less between the four products in the best-served neighbourhoods than in the least-served neighbourhoods (\figref{fig:sensitivity}B). For instance, the three least-served neighbourhoods contain 11.0--15.2\% of Beirut's estimated residents across products (a spread of 4.24 percentage points), compared with 4.2--4.6\% (0.44 percentage points) in the three best-served.

\section{Discussion}

Population-based findings in Beirut depend on the choice of gridded population product. Meta HRSL and GHS-POP, which allocate residents to detected buildings or built-up volume, agree most closely despite their different native spatial resolutions. WorldPop 2025 spreads population more evenly within settlement extents. This makes its most populated cells less distinct and may partly explain its low agreement with the other products, including WorldPop 2020, which shares the same native spatial resolution. \textcite{Stiller2025} also compared population datasets for public transport accessibility in Medellín, Colombia. They found that global population products had limitations for this purpose. The present study shows a similar sensitivity in Beirut. Variation in estimated population shares across products is greater in the least-served neighbourhoods than in the best-served. Decisions in these areas should therefore not rely on a single population product. This is particularly important in data-scarce cities in the Global South.

A further source of uncertainty lies in the representation of pedestrian access to bus stops. Euclidean distance provides a simplified measure of stop proximity and may overestimate accessibility where actual walking routes are indirect or obstructed \parencite{vanderWaerden2024}. Although network-based distances account for street geometry, their reliability depends on the representation of pedestrian connections and shortcuts \parencite{Zielstra2011}. Both approaches therefore have limitations in representing walking accessibility. Improving these estimates would require verification of pedestrian routes, crossings and bus stop locations, supported where possible by field observations.

The analysis covers only the formal ACTC network. Informal route data from the Bus Map Project \parencite{Assaf2021}, including stop locations and timetables, could not be verified and were not included in this study. In addition, the ACTC formal bus network began operating in 2024, and the transport data used are from 2026. The population estimates refer to 2020 and 2025, spanning years before and after the transport network's launch. Differences in reference years may therefore contribute to the observed disagreement between population products. Nevertheless, these products provide a practical basis for comparison given the limited availability of population data.

Previous studies have used population density alongside PTAL to identify areas potentially requiring public transport improvements \parencite{Adhvaryu2019}, estimated observed demand from smart card data \parencite{SariAslam2025a}, and combined accessibility with population-based demand indicators to assess transit deserts \parencite{Yadav2024}. The present study compares alternative population estimates alongside formal bus accessibility without classifying transit deserts.

\section{Conclusion}

This chapter presents, to the best of our knowledge, the first application of the Public Transport Accessibility Levels (PTAL) method to Beirut Governorate and examines how the choice of AI-derived gridded population data affects the interpretation of public transport accessibility. First, the PTAL assessment maps accessibility to Beirut's formal bus network, providing city planners and residents with a basis for understanding where access is relatively high or low. The analysis identifies Horch, Tariq El-Jdideh and Mar Elias as the least-served neighbourhoods, and Amlieh, Qobayat and Hôtel Dieu as the best-served. Second, comparing four population products alongside this fixed accessibility assessment shows how population dataset choice can affect the evidence used to consider transport interventions. At the 100~m grid-cell scale, Jaccard similarities of 5.6--42.4\% at the top 10\% threshold demonstrate limited spatial agreement in identifying the most populated locations. Meta HRSL and GHS-POP agree most closely at every threshold. At the neighbourhood level, estimated population shares differ less between products in the best-served neighbourhoods than in the least-served across all group sizes examined. The three best-served neighbourhoods account for 4.2--4.6\% of Beirut's estimated residents across products, compared with 11.0--15.2\% in the three least-served neighbourhoods.

Neighbourhood-level assessments can help identify priorities for public transport improvements, while identifying specific population concentrations remains sensitive to dataset choice. AI-derived population estimates can guide planning in data-scarce cities but require caution. Accessibility assessments should compare alternative population estimates, communicate uncertainty clearly, and validate fine-scale planning decisions against local evidence where available.

\printbibliography

\end{document}